# Quasi-bound rings in the continuum with photonic time crystals

Haoyu Qin[1†], Weixuan Zhang[1†*], Lei Huang[1], Xiangdong Zhang[1*]

*[1]Key Laboratory of advanced optoelectronic quantum architecture and measurements of Ministry of Education, Beijing Key Laboratory of Nanophotonics & Ultrafine Optoelectronic Systems, School of Physics, Beijing Institute of Technology, 100081 Beijing, China.*

*[†]These authors contributed equally to this work.*

*[*]Corresponding author. E-mail: zhangxd@bit.edu.cn; zhangwx@bit.edu.cn*

Trapping electromagnetic waves in open systems plays an important role in photonic science and applications. Bound states in the continuum (BICs) provide a powerful route towards this goal. To date, optical implementations have largely relied on elaborately engineered spatial structures, such as photonic crystals (PCs), where isolated nonradiative points in frequency bands support ultrahigh-Q resonances and polarization vortices. Recently, photonic time crystals (PTCs), whose parameters are periodically modulated in time while remaining spatially uniform, have attracted widespread attention. Whether BIC-based wave trapping can exist in PTCs, and what novel phenomena it may exhibit, remain open questions. Here, we reveal a distinct type of BIC in the momentum bands ($k$-bands) of PTCs, where all modes within a ring-shaped region behave as quasi-BICs. We term this novel state a quasi-bound ring in the continuum (quasi-BRIC). Specifically, continuous rotational symmetry and suitably designed temporal modulation result in a nonradiative ring in the continuum (NRRIC) at a designed Floquet channel. Such an NRRIC acts as a topologically protected domain wall, where wave polarizations exhibit opposite winding directions in two regions of momentum space separated by NRRIC. Moreover, as all $k$-band modes possess infinite radiation channels with separate frequencies, multiple NRRICs constructed by a well-designed temporal structure in PTC are adopted to suppress radiation of all dominant channels, leading to the realization of quasi-BRICs. All phenomena are validated through full-wave simulations. Our results establish $k$-band engineering in PTCs as a route to wave trapping and polarization control.

Bound states in the continuum (BICs) are localized modes with infinite Q factors despite lying inside the continuum of free-space radiation [1-4]. In optics, BIC-based wave trapping has so far been realized in spatially structured systems such as photonic crystals (PCs). There, BICs appear as far-field radiation singularities with polarization vortices, which give them topological robustness [5-7]. These properties underpin low-threshold lasers [8-10], vortex-beam generation [11, 12], label-free optical sensing [13], and related applications [14]. However, conventional optical BICs are not dynamically tunable. Meanwhile, the point-like topological singularities of BICs demand precise frequency and angle matching for excitation. Strategies that merge or multiply radiation singularities, such as super BICs, merged BICs and moiré BICs [15-18], could improve the robustness for excitation and fabrication, but they also require more elaborate spatial patterning. Therefore, exploring new types of BICs to resolve these limitations constitutes an important research direction.

On the other hand, time-varying photonic systems provide a complementary degree of freedom for wave control [19-26]. Among them, photonic time crystals (PTCs) are one of the most typical schemes, which introduce periodic modulation of material parameters in the time domain. Their temporal periodicity produces momentum gaps ($k$-gaps) and momentum bands ($k$-bands), the temporal counterparts of frequency gaps ($\omega$-gaps) and frequency bands ($\omega$-bands) in PCs [27-31]. Notably, $k$-gap modes can exchange energy with modulation sources and control waves in temporal dimension, enabling $k$-gap amplification and lasing [32-36], temporal topological states [37-40], coherent wave absorption [41], non-reciprocal beamforming [42, 43], and so on [44-46]. However, how $k$-band modes can be adopted to manipulate electromagnetic waves, such as the construction of BIC-like modes, is still to be explored. Recent studies have introduced the construction of time-domain BIC through temporal potential design [47, 48]. This novel state is bound along the temporal coordinate rather than trapped in space. Thus, whether PTCs can host BIC-like modes for wave trapping, and what novel topology such modes would carry, remain open questions.

In this Letter, we show that a PTC based on a temporally modulated effective capacitive surface supports ring-shaped quasi-BICs in its momentum bands, where all modes in an annular region exhibit suppressed radiation. We call this family a quasi-bound ring in the continuum (quasi-BRIC). Unlike conventional PC BICs, which arise from nonradiative points in the continuum (NRPICs), quasi-BRICs are organized by nonradiative rings in the continuum (NRRICs). Each NRRIC is a topologically protected domain wall in momentum space, across which the local polarization coefficient reverses sign. A key difference from PC Bloch modes below the diffraction limit is that each PTC $k$-band Floquet-Bloch mode couples to multiple radiation channels at distinct frequencies. We therefore engineer the temporal modulation to generate multiple NRRICs and suppress the dominant leakage channels, realizing a quasi-BRIC. Our work provides a foundation for exploring $k$-band modes in electromagnetic wave manipulation, and paves the way for constructing novel photonic devices using time-varying media.

*Engineering nonradiative rings in the continuum with photonic time crystals.* We first compare the band dispersion and far-field radiation of PCs and PTCs to elucidate the distinct nature of nonradiative modes in two systems. In a PC (Fig. 1a), the effective capacitive surface $C(x,y)$ is modulated periodically in space and is constant in time, producing $\omega$-bands separated by $\omega$-gaps. Modes above the light cone can couple to the free-space continuum and radiate into the far-field region. Below the diffraction limit, an $\omega$-band NRPIC eliminates the single open radiation channel, forming a BIC accompanied by a polarization vortex, as shown in the top-right inset of Fig. 1a. In a PTC (Fig. 1b), by contrast, the effective capacitive surface $C(t)$ is periodically modulated in time and is uniform in space. The temporal periodicity enables the PTC to support *k*-bands and *k*-gaps. By designing the temporal modulation, one can cancel the far-field radiation of selected *k*-band frequency channels, in analogy with an NRPIC in PCs. Owing to the continuous rotational symmetry of PTC, it does not support an isolated NRPIC, but instead hosts an NRRIC, a 1D ring in the PTC *k*-band that decouples from the radiation continuum. The NRRIC can also reshape the far-field polarization nearby, where the polarization vectors always rotate either clockwise or counterclockwise, while the circulation directions on the inner and outer sides of the NRRIC are opposite, as shown in the top-right inset of Fig. 1b. Thus, the NRRIC behaves as a topological domain wall. We stress that, although in PTCs, the polarization vector also forms a vortex centered at the origin of *k*-space, as a direct result of the rotational symmetry, the center of this vortex is topologically trivial, instead of a zero point of radiation (see details in S1 of SM [49]).

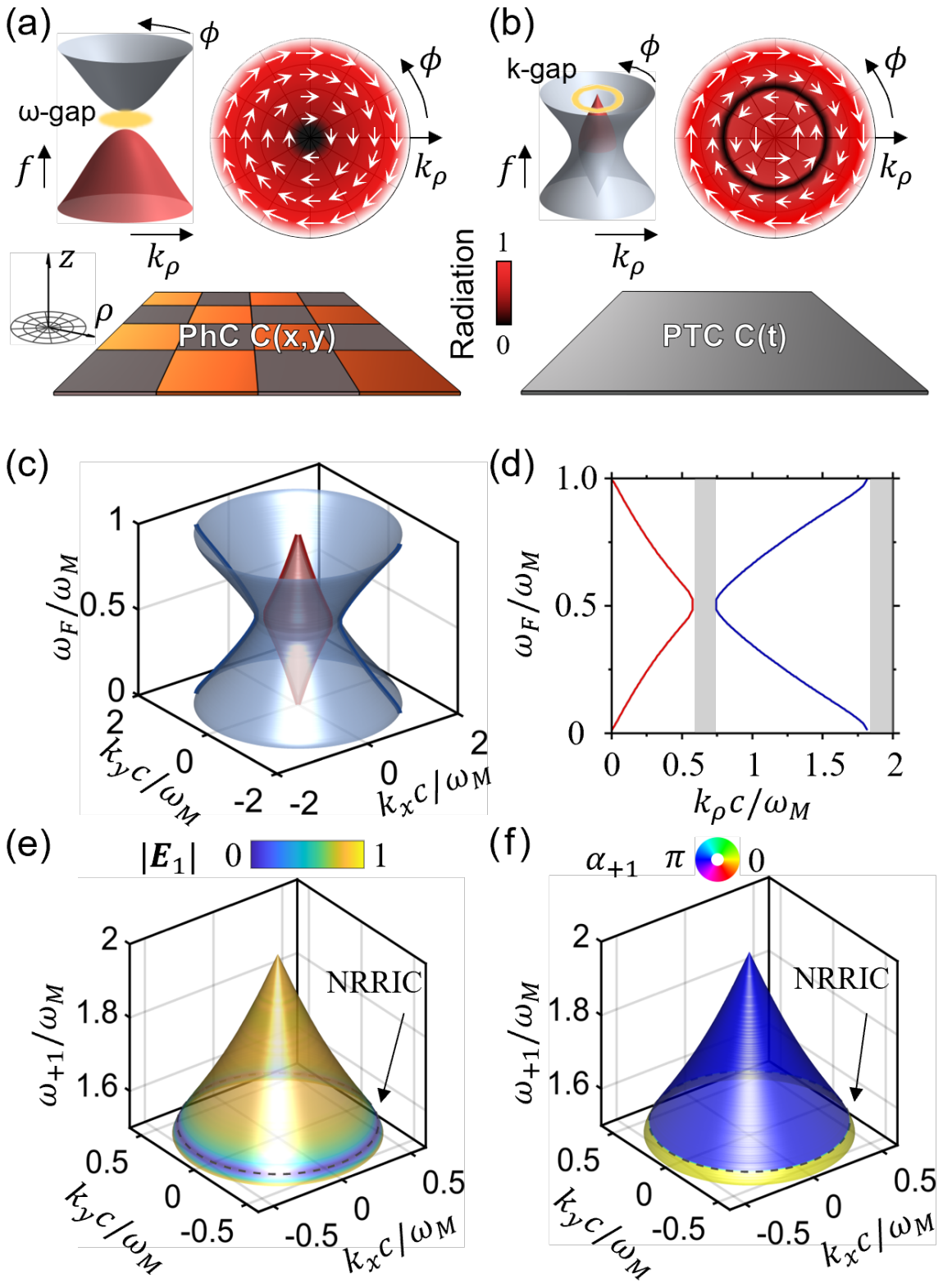

**FIG. 1.** (a) and (b) Schematic illustrations of the spatial structure of the PC (PTC), the $\omega$-band (*k*-band), and the radiation of selected band regions (highlighted in red) in momentum space. The $\omega$-gap (*k*-gap) is indicated by the yellow-shaded region. White arrows denote the polarization direction, and the radiation amplitude is shown by color mapping. (c) and (d) Calculated *k*-band of the PTC. Only band 1 (red) and band 2 (blue) are shown here. (d) shows a cross section of the band structure along the $k_\rho$-direction, with the *k*-gap marked by gray shading. (e) Colormap of the field-amplitude of the $+1^{\text{st}}$ channel of band 1. The position of the NRRIC is marked by the black dashed line. (f) Colormap of the polarization phase of the $+1^{\text{st}}$ channel of band 1. A phase jump of $\pi$ appears between two sides of NRRIC.

Next, we present a specific scheme for constructing NRRICs in PTCs. Consider a cylindrical coordinate system with position vector $\boldsymbol{r} = \rho\hat{\rho} + z\hat{z}$, where $\hat{\rho}$ is the radial unit vector, $\hat{z}$ is the axial unit vector, and $\hat{\phi}$ is the azimuthal unit vector satisfying $\hat{\rho} \times \hat{\phi} = \hat{z}$. In the plane at $z = 0$, there is an effective capacitive surface that is periodically modulated in time while remaining spatially uniform, with an extended air region above it. The effective capacitance is $C(t) = C_{ave} \sum_{p\in\mathbb{Z}} c_p \mathrm{e}^{ip\omega_M t}$, where $\omega_M = 2\pi/T_M$ is the modulation angular frequency, $C_{ave}$ is the average capacitance, and $c_p$ is the dimensionless Fourier coefficient of modulation order $p$ ($c_0$ is fixed to 1). At the surface ($z = 0$), the electromagnetic fields satisfy $\hat{z} \times \boldsymbol{H} = d[C(t)\boldsymbol{E}_T]/dt$, where $\boldsymbol{H}$ is the magnetic field and $\boldsymbol{E}_T$ is the projection of the electric field onto the transverse plane.

The eigen-fields follow directly from the PTC symmetries. At first, temporally discrete translational symmetry requires the *k*-band modes to satisfy the Floquet theorem: $\boldsymbol{E}(\boldsymbol{r},\boldsymbol{t}) = \sum_n \boldsymbol{E}_n(\boldsymbol{r})e^{i\omega_n t}$, where $\omega_n = \omega_F + n\omega_M$ with $\omega_F$ being the Floquet eigenfrequency ($\mathrm{Re}(\omega_F) \in (0,\ \omega_M)$), $n$ being an integer, and $\boldsymbol{E}_n(\boldsymbol{r})$ denoting the field profile of the $n^{\text{th}}$-order quasi-plane wave (also referred to as the $n^{\text{th}}$ channel). It should be emphasized that, unlike previous theories [33], we also introduce an imaginary part to $\omega_F$ to characterize the loss effect of *k*-band modes, thereby ensuring that the eigen-field satisfies the Poynting theorem (see details in S2 of SM [49]). Second, spatially continuous translational symmetry allows *k*-band modes to have a conserved in-plane propagation wave vector $\boldsymbol{k}_T = (k_\rho, \phi) = (k_x, k_y)$, where $k_\rho$ and $\phi$ are respectively the radial coordinate and azimuthal angle of $\boldsymbol{k}_T$ in polar coordinates, with $k_x = k_\rho \cos(\phi)$ and $k_y = k_\rho \sin(\phi)$. Therefore, the $n^{\text{th}}$-order quasi-plane wave can be further written as $\boldsymbol{E}_n(\boldsymbol{r}) = \boldsymbol{E}_n(z)e^{-i\boldsymbol{k}_T \cdot \boldsymbol{\rho}}$, where $\boldsymbol{\rho} = (x, y)$, and $\boldsymbol{E}_n(z)$ is the spatial variation of the $n^{\text{th}}$-order quasi-plane wave along the *z*-direction. Third, spatially continuous rotational symmetry results in the isotropic band and radiation features of the PTC, which is the origin of the “ring-shape” of quasi-BRICs. Fourth, any plane passing through the *z*-axis is a mirror-symmetry plane of the PTC. Therefore, the polarizations of *k*-band modes must be either parallel or perpendicular to this mirror-symmetry plane. Thus, we can classify *k*-band modes into two categories: the *P*-mode, with *p*-polarized electric field and *s*-polarized magnetic field, and the *S*-mode, with *s*-polarized electric field and *p*- polarized magnetic field. In the following, we focus on *S*-modes. In addition, because the capacitance modulation is confined to the $z = 0$ plane, the field distribution along the $z$-direction can be written as $\boldsymbol{E}_n(z) = \boldsymbol{E}_n e^{-\gamma_n z}$, where $\boldsymbol{E}_n = E_{n,\phi}\hat{\phi}$ is the polarization of the $n^{\text{th}}$-order quasi-plane wave, and $\gamma_n$ is the effective wave number or decay rate along the $z$-direction, depending on whether the free-space wavevector $k = |\text{Re}(\omega_n)|/c$ is larger or smaller than $k_\rho$. Here, c is the speed of light in vacuum, $E_{n,\phi}$ is the complex scalar coefficient along the real azimuthal unit vector, and $|\boldsymbol{E}_n|$ denotes the amplitude of the channel electric-field vector. According to the symmetry analysis, the PTC eigen-field can be written as:

$$\boldsymbol{E}(\boldsymbol{r}, \boldsymbol{t}) = \sum_n \boldsymbol{E}_n e^{-\gamma_n z} e^{-i\boldsymbol{k}_T \cdot \boldsymbol{\rho}} e^{i\omega_n t}. \quad (1)$$

Combining the surface capacitance boundary condition, the Floquet theorem, and Maxwell’s equations with the Fourier-series expansion method, we can analytically obtain the band dispersion and eigen-field polarization in PTCs (see S2 of SM [49] for details).

We first consider a PTC with only the $\pm 1^{\text{st}}$- and $\pm 2^{\text{nd}}$-order surface capacitance modulations, $c_{\pm 1} = 0.225$ and $c_{\pm 2} = 0.075\text{e}^{\mp i0.003\pi}$, with modulation period $T_M = 0.5\ \text{ns}$ and $C_{ave} = 0.4\ \text{pF}$. Fig. 1c shows the calculated band structure, which exhibits continuous rotational symmetry in the $\boldsymbol{k}_T$-plane. To present the band structure more clearly, we show a cross section of the band structure along the $k_\rho$-direction in Fig. 1d, where only the first two bands are displayed. By designing the modulation strength of different Fourier orders, the coupling between specific *k*-bands and the size of *k*-gaps can be controlled (see S3 of SM [49] for details). As a result, the simultaneous introduction of $\pm 1^{\text{st}}$- and $\pm 2^{\text{nd}}$-order modulations can lead to the pronounced opening of the first two *k*-gaps (gray regions).

We now analyze the radiation characteristics of the *k*-band modes. According to Eq. (1), each *k*-band mode corresponds to a superposition of quasi-plane waves with the same $\boldsymbol{k}_T$ but different $\omega_n$ separated by integer multiples of the $\omega_M$. For a radiative quasi-plane wave of order *n* $[|\text{Re}(\omega_n/c)| > k_\rho]$, the electromagnetic field takes the form of the plane wave in the far field. In this case, $\boldsymbol{E}_n$ is the electric-field polarization of the plane wave, and the radiation polar angle and azimuthal angle are $\theta_n = \text{asin}(k_\rho c/\text{Re}(\omega_n))$ and $\phi_n = \phi$, respectively. Fig. 1e plots the polarization amplitude $|\boldsymbol{E}_n|$ (the colormap) of the upper half of band 1 ($0.5 < \text{Re}(\omega_F)/\omega_M \leq 1$) in the $+1^{\text{st}}$ channel ($1.5 < \text{Re}(\omega_n)/\omega_M \leq 2$). It can be seen that at $\text{Re}(\omega_n)/\omega_M = 1.538$ ($k_\rho c/\omega_M = 0.582$), $|\boldsymbol{E}_1|$ vanishes for all values of $\phi$ (the black dashed line), indicating the formation of NRRIC. On the two sides of NRRIC, $\boldsymbol{E}_1$ reverses direction, which manifests as an abrupt $\pi$ jump of polarization phase $\alpha_1 = \arg(\boldsymbol{E}_{1,\phi})$, as shown in Fig. 1f.

The non-radiative feature of NRRIC is reminiscent of the topological vortex associated with the BIC in PCs. Normally, $\boldsymbol{E}_n$ is a complex vector with four independent degrees of freedom (DOF). $C_2^z T$ symmetry ($C_2^z$ is 180° rotation around the z-axis and $T$ is the time reversal symmetry) reduces the DOF to two in PCs. Therefore, non-radiative points can be found in a 2D $\boldsymbol{k}_T$-space [5]. Differently, in PTCs, owing to the continuous mirror symmetry of PTC, $\boldsymbol{E}_n$ of any *S*-mode must be either parallel or antiparallel to $\hat{\phi}$, which further reduces the DOF of $\boldsymbol{E}_n$ to one. In this case, zero-points of $\boldsymbol{E}_n$ form a 1D ring in the 2D $\boldsymbol{k}_T$-space, and consequently, the distribution of $\boldsymbol{E}_n$ forms a domain wall, instead of a vortex, in the $\boldsymbol{k}_T$-space. In S4 of SM [49], we provide a comprehensive comparison of the topological characterizations of BICs and NRRICs. We note that, the weak radiation of PTCs results in a quasi-Hermitian system that slightly breaks $T$ symmetry. As a result, a minor fine-tuning phase delay of $c_{\pm 2}$ is critical for a rigorous zero of $|\boldsymbol{E}_1|$. Perturbations in $c_p$ will shift the NRRIC position (with a finely tuned phase delay) rather than eliminate the NRRIC, indicating the topological robustness of the NRRIC (see S5 of SM [49] for details). However, if perturbations break the continuous mirror and rotational symmetry, NRRIC will disappear or split into isolated zero-points, depending on the remaining symmetries (see S6 of SM [49] for details).

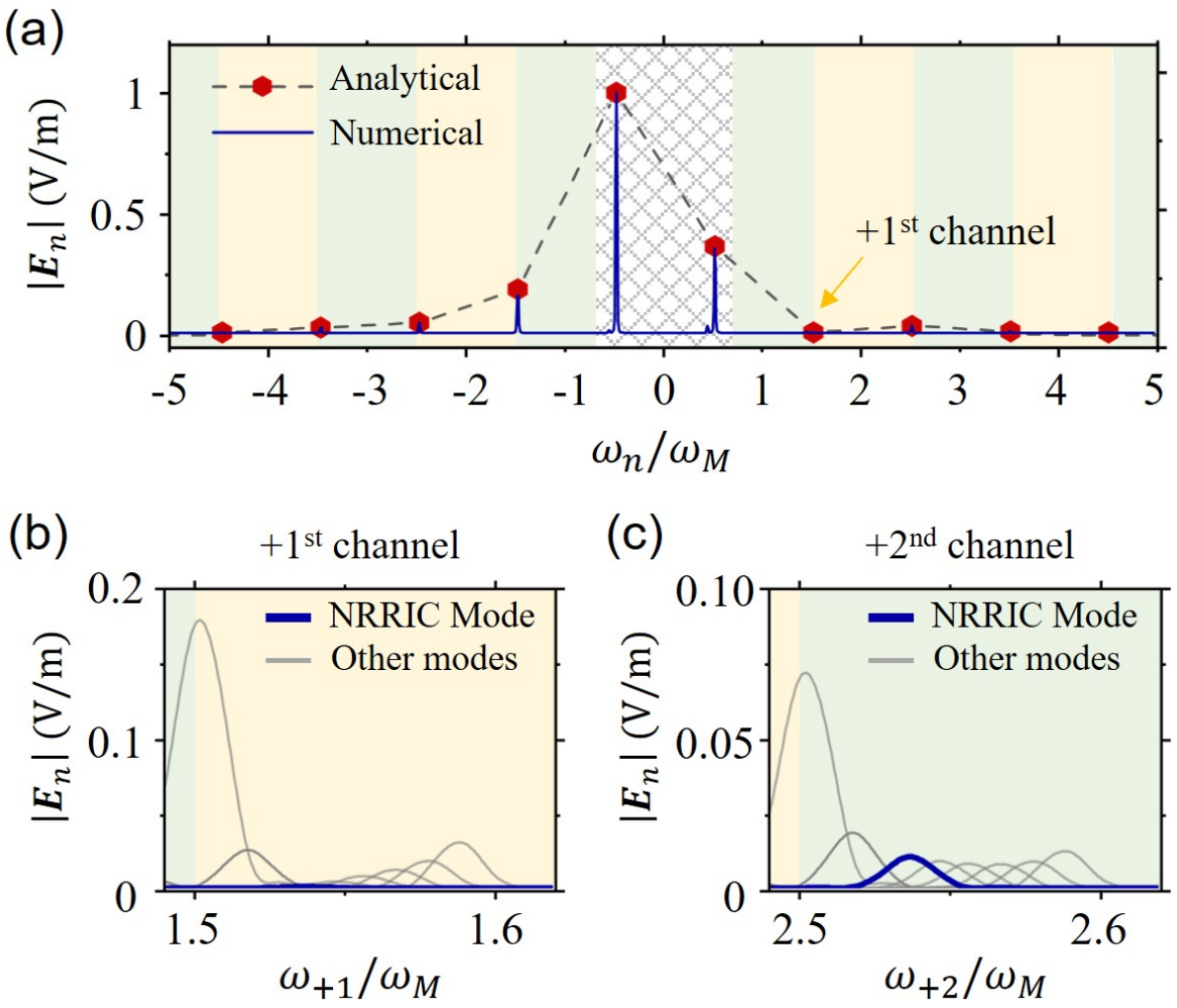

**FIG. 2.** (a) Comparison between the numerical field-amplitude spectrum (blue solid curve) after the excitation of NRRIC mode and the analytical polarization-amplitude of different orders of the same mode (dotted curves). The alternating yellow and green backgrounds denote channels of different orders, while the hatched region lies below the light cone and is therefore nonradiative. The $+1^{\text{st}}$ channel where the NRRIC resides is indicated by the arrow. (b) and (c) Enlarged views of the field-amplitude spectra in the $+1^{\text{st}}$ and $+2^{\text{nd}}$ channels for the NRRIC mode and its neighboring modes.

Then, we perform first-principles full-wave simulations (the finite-element method) to further verify the existence of NRRIC in PTCs. Specifically, we selectively excite the *k*-band mode possessing the NRRIC and measure the electric field after the excitation is turned off, which is then converted into the normalized field-amplitude spectra (see the S7 of SM [49] for details in simulations). It should be emphasized that, since the field decays exponentially in time, the corresponding spectral peaks exhibit broadening. In addition, the spectra from the near fields are considered, enabling the simultaneous acquisition of the field-amplitude information of both the surface-guided and the radiative waves (see S8 of SM [49] for a comparison of the near-field and far-field spectra). In Fig. 2a, the field-amplitude spectrum is shown as the blue solid curve, while, for comparison, the polarization amplitudes of different channels, $|\boldsymbol{E}_n|$, obtained from the analytical calculation are plotted as dotted curves. We find that the spectrum obtained from the full-wave calculation is in good agreement with the analytical result, thereby confirming the accuracy of the mode excitation. The $0^{th}$ and $-1^{st}$ channels lie below the light cone (the hatched region) and are therefore nonradiative. Among the remaining radiative channels (with alternating yellow and green backgrounds marking channels of different orders), only the $+1^{st}$ channel exhibits the zero amplitude, thereby confirming the nonradiative nature of NRRIC. The non-zero higher-order amplitudes in Fig. 2a arise from the convergence of the Floquet expansion, without the phase discontinuity that identifies an NRRIC (see details in S9 of SM [49]). To further illustrate the disappearance of the radiation induced by NRRIC, we excite different $k$-band modes near the nonradiative ring ($\mathrm{Re}(\omega_F)/\omega_M$ ranging from 0.508 to 0.588 with an interval of 0.01, where the NRRIC corresponds to modes with $\mathrm{Re}(\omega_F)/\omega_M = 0.538$), and plot the resulting field-amplitude spectra in the $+1^{st}$ and $+2^{nd}$ channels, as shown in Figs. 2b and 2c. In the $+1^{st}$ channel where the NRRIC exists (Fig. 2b), as the center frequency of each peak increases, the field-amplitude exhibits a pronounced zero point at the NRRIC position, which agrees well with the theoretical prediction. In contrast, for the $+2^{nd}$ channel in which the NRRIC does not exist (Fig. 2c), no zero point appears for field-amplitude spectra as the center frequency of each peak increases.

*The construction of quasi-bound rings in the continuum with photonic time crystals.* As shown above, the NRRIC can suppress the radiation of quasi-plane waves of specific orders within a ring-shaped 1D subspace of the $k$-band. However, unlike the $\omega$-band mode in PC below the diffraction limit, which has only a single radiation channel, the $k$-band mode possesses infinitely many radiation channels of different orders. As the magnitude of the Floquet-channel index increases, the channel frequency also increases and the radiation polar angle gradually approaches zero, as shown in the left panel of Fig. 3a. Therefore, a single NRRIC is insufficient to suppress the radiation of a $k$-band mode. We note that multiple dominant radiation channels exist for each $k$-band mode, and the radiation of higher-order channels converges to zero with increasing $n$. Therefore, although it is impossible to construct perfectly nonradiative $k$-band modes in the continuum by suppressing all radiation channels, one can still realize a quasi-BRIC with multiple NRRICs, suppressing the major radiation channels of the $k$-band modes, as shown in the right panel of Fig. 3a.

In the PTC structure of Fig. 1, we introduce only $\pm 1^{st}$- and $\pm 2^{nd}$-order modulations, which couple low-frequency surface-guided modes and thereby generate a single NRRIC in the low-order channel. To construct NRRICs in all dominant radiation channels with higher frequencies, the higher-order modulations should be introduced. Fig. 3b compares the effective capacitance modulation used to construct the quasi-BRIC (the red line, Modulation 2) with the above capacitance modulation that produces only a single NRRIC (the black line, Modulation 1). For Modulation 2, the modulation period is $T_M = 0.5\ \mathrm{ns}$, the average capacitance is $C_{ave} = 0.4\ \mathrm{pF}$, $c_0 = 1$, and the modulation of each order is given by $c_{\pm p} = (-1)^{p-1}\,[0.01 - 0.01(p-1)/N]$ for $0 < p \leq N$ and $c_{\pm p} = 0$ for $p > N$. Here $N=6$ is the highest retained modulation order. A decreasing modulation strength with respect to modulation order can minimize the radiation through high-order Floquet channels (see details in S10 of SM [49]). Under this modulation, NRRICs exist from the $-7^{th}$ to $+6^{th}$ radiative channels (see S11 of SM [49] for the $|\boldsymbol{E}_n|$ and $\alpha_n$ distributions in the vicinity of NRRICs). All NRRICs appear near the $k$-gap between band 1 and band 2 (at $\omega_n = 0.5\omega_M + n\omega_M$), which significantly suppresses the dominant radiation channels of all $k$-band modes near the $k$-gap, forming a ring-shaped region where radiation is significantly suppressed, namely the quasi-BRIC.

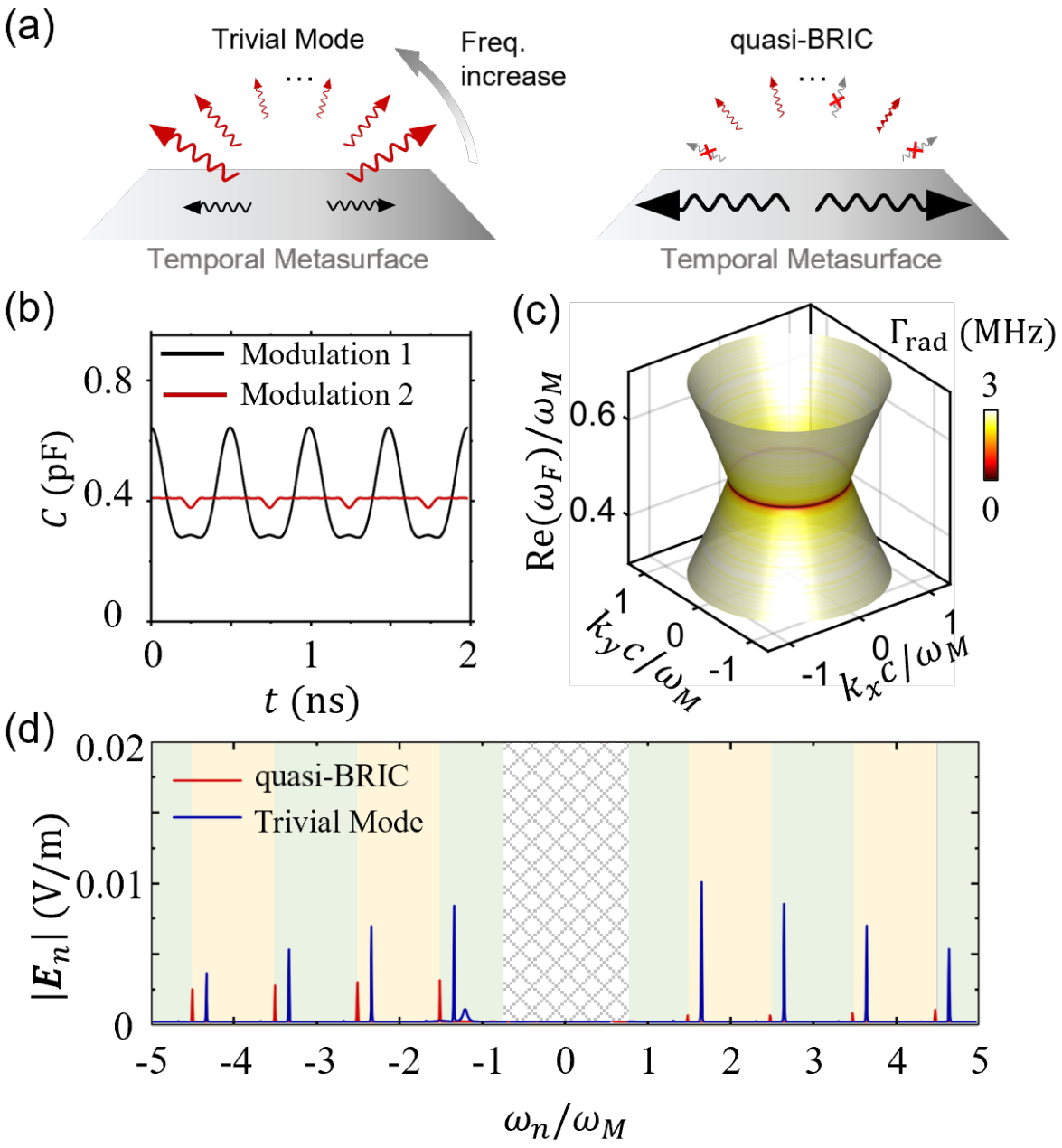

**FIG. 3.** (a) Schematic illustration of the radiation from a trivial mode and quasi-BRIC. As the magnitude of the channel index increases, the radiation frequency increases, the radiation polar angle approaches zero, and the radiation amplitude continuously converges to zero. The energy of the surface-guided waves (black arrows) is weak. For the quasi-BRIC, the major radiation channels are partially or completely suppressed, such that the radiation amplitudes are sufficiently low, while the energy of the surface-guided waves is relatively strong. (b) Temporal capacitance modulation functions corresponding to the construction of a single NRRIC (Modulation 1) and the quasi-BRIC (Modulation 2). (c) Radiative decay rate $\Gamma_{rad}$ of band 2, shown using color mapping, with band 1 omitted. A segment of ring-shaped $k$-band modes with strongly suppressed radiation appears, corresponding to the quasi-BRIC. (d) Normalized field-amplitude spectra of the trivial mode and the quasi-BRIC. The hatched background denotes the nonradiative orders below the light cone (not shown).

To further demonstrate the overall radiation-suppression effect of multiple NRRICs on the *k*-band modes, we define and calculate the radiative decay rate of the *k*-band mode as $\Gamma_{rad} = P_{rad}/U_{air}$, where $P_{rad}$ is the spatiotemporally averaged radiation power and $U_{air}$ is the spatiotemporally averaged electromagnetic energy. A specific definition is provided in S12 of SM [49]. The calculated results are presented together with the 3D band structure by a colormap, as shown in Fig. 3c (only the second *k*-band is displayed). Near $\omega_F = 0.5\omega_M$, there exists a ring-shaped region whose radiative decay rate is significantly lower than that of the other parts of the band, demonstrating the existence of quasi-BRIC. As a direct comparison, a trivial mode ($Re(\omega_F)/\omega_M = 0.6692$ with $k_\rho c/\omega_M = 1.08$) and the quasi-BRIC ($Re(\omega_F)/\omega_M = 0.4996$ with $k_\rho c/\omega_M = 0.6919$) respectively have $\Gamma_{rad} =$ 2.81 and 0.158 MHz, giving a suppression factor of 17.8. Moreover, such a suppression factor is able to be improved by increasing the highest retained modulation order (see details in S10 of SM [49]).

Finally, we further demonstrate the quasi-BRIC through full-wave simulations. For comparison, we respectively excite the trivial mode and the quasi-BRIC mode, and analyze their field-amplitude spectra, as shown in Fig. 3d. The field amplitudes of the quasi-BRIC at all radiative channels (red curves) are overall lower than those of the trivial mode (blue curves), demonstrating the radiation suppression exerted by multiple NRRICs of the quasi-BRIC. It is noted that these NRRICs lie near, but generally not at the same point, so for the specific mode considered here, there is residual radiation at each channel (as shown in S11 of SM [49]).

*Experimental feasibility of quasi-BRICs.* In this part, we further discuss the experimental feasibility of quasi-BRICs. The main challenge lies in implementing PTCs with the required temporal modulation. One potential platform is the temporally modulated metasurface, which can be modeled as an effective capacitive surface [33]. In these platforms, the temporal modulation relies on the use of the varactors or multipliers, which determine the modulation bandwidth and depth. To construct quasi-BRICs (in Fig. 3c), a modulation depth of 8.17% and a modulation bandwidth of 10 GHz are required, which can be satisfied by current varactors or multipliers. We also discuss how spatial nonuniformity, finite sample size and material loss affect the observation of quasi-BRICs (see S13 of SM [49] for details). An alternative approach is to employ $\varepsilon$-near-zero media, where temporal modulation is realized through optically pumped nonlinear responses [50-53]. Because the pumped region can remain uniform, this approach offers an advantage in suppressing spatial inhomogeneity.

In conclusion, we have proposed the PTC quasi-BRIC, namely a ring-shaped region of the *k*-band structure that lies within the continuum and exhibits quasi-BIC behavior. We find that the existence of quasi-BRIC relies on multiple NRRICs, which can be constructed by suitably tuning the Fourier coefficients of the temporal modulation. NRRICs possess the ability to suppress radiation in specific radiation channels and exhibit topological domain walls with a well-defined topological number. Symmetry plays a crucial role in the construction of the quasi-BRIC, which is enabled by the ability of the PTC to manipulate optical fields without relying on spatial structural modulation. The radiation characteristics of NRRICs and quasi-BRICs have been validated by full-wave simulations. Our work proposes a new approach for the wave confinement within the continuum, enabling potential applications such as multi-frequency wave-trapping, ultrasensitive sensing and structural beam generation in time-varying media.

*Acknowledgments*—This work is supported by the National Key R & D Program of China under Grant No. 2022YFA1404900, National Natural Science Foundation of China No. 12422411 and No. 12674001, and Beijing Natural Science Foundation No. 1242027.

*Data availability*—The data that support the findings of this article are not publicly available. The data are available from the authors upon reasonable request.